\newif
\ifshortver
\shortvertrue
\shortverfalse

\ifshortver
\documentclass[conference]{IEEEtran}
\else
\documentclass[english, onecolumn]{IEEEtran}
\fi
\IEEEoverridecommandlockouts

\usepackage{amsmath}
\usepackage{amssymb}
\usepackage{amsthm}
\usepackage{amsfonts}
\usepackage{bm}
\usepackage{booktabs}
\usepackage{cite}
\usepackage{hyperref}
\usepackage{xcolor}
\usepackage[T1]{fontenc}
\usepackage{times}
\usepackage{graphicx}
\usepackage{mathtools}
\allowdisplaybreaks
\usepackage{tikz}
\usetikzlibrary{arrows.meta}

\theoremstyle{plain}
\newtheorem{theorem}{Theorem}
\newtheorem{lemma}[theorem]{Lemma}

\newtheorem{proposition}[theorem]{Proposition}
\theoremstyle{definition}

\theoremstyle{remark}
\newtheorem{remark}{Remark}

\newcommand{\Tr}{\operatorname{Tr}}
\newcommand{\supp}{\operatorname{supp}}

\title{
New Generalization Bounds for Quantum Learning \\
via $f$-Divergences and Maximal Leakage
}

\ifshortver
\author{
\IEEEauthorblockN{Zihe Zhou}
\IEEEauthorblockA{
\textit{University of Oxford}\\
Oxford, UK}
\and
\IEEEauthorblockN{Chun Hei Michael Shiu}
\IEEEauthorblockA{
\textit{University of British Columbia}\\
Vancouver, Canada}
\and
\IEEEauthorblockN{Yanxiao Liu}
\IEEEauthorblockA{
\textit{Imperial College London}\\
London, UK 
}
}
\else
\author{%
  \IEEEauthorblockN{
    Zihe Zhou,
    Chun Hei Michael Shiu, 
    Yanxiao Liu
    } \\
\thanks{Zihe Zhou was with the University of Oxford, UK.

Chun Hei Michael Shiu is with the Department of Electrical and Computer Engineering, University of British Columbia, Canada. 

Yanxiao Liu is with the Department of Electrical and Electronic Engineering, Imperial College London, UK. Email: y.liu2@imperial.ac.uk
}
}
\fi

\begin{document}

\maketitle

\begin{abstract}
We study single-draw, high-probability generalization guarantees for learning from classical-quantum data, following the framework of Caro et al.\ and Warsi et al. The analysis naturally separates into two layers: an inner quantum reference-tail bound, which accounts for quantum-state dependence in the loss, and an outer classical change-of-measure step, which accounts for the dependence between the training sample and the learned hypothesis. We refine both layers. For the outer layer, we apply data processing to the indicator of the bad-generalization event, yielding bounds based on general $f$-divergences, including hockey-stick divergence, as well as Sibson--R\'enyi information and maximal leakage. For the inner layer, we develop a loss-sensitive quantum correction based on quantum hockey-stick divergence and combine it with one-sided Chernoff concentration to obtain a sharper reference tail. We evaluate the two refinements, separately and jointly, using a Bell-augmented QNN selection example on real data and a multi-tier randomized-reveal channel, both with a nonzero quantum correction. The results demonstrate that improvements to the classical and quantum layers are complementary and can jointly yield tighter high-probability generalization bounds.
\end{abstract} 

\section{Introduction}
\label{sec::intro}

A randomized learning algorithm $P_{W|S}$ can be characterized by a probabilistic mapping from input $S$ to output hypothesis $W$. 
A learning algorithm \emph{generalizes} when its performance on a training sample persists on fresh data from the same population, as quantified by the \emph{generalization error}. 
Low generalization error implies better generalization performance.

In the past decade, information-theoretic generalization bounds have been extensively studied~\cite{russo2016controlling, xu2017information, steinke2020reasoning, esposito2021generalization, bu2020tightening, sefidgaran2022rate, chu2023unified, liu2026tighter, liu2026generalization}, which usually quantify the dependence between the training sample and the output hypothesis via different information measures.
There exist two major classes of generalization bounds, namely expectation bounds, which guarantee the algorithm's behavior averaged over the sample and algorithmic randomness, and single-draw bounds, which guarantee the tail probability of the generalization error for a single drawn hypothesis.
We focus on the latter, for which Esposito et al.~\cite{esposito2021generalization} utilized R\'enyi divergences, $f$-divergences, and maximal leakage, while \cite{liu2026tighter} utilized change-of-measure inequalities~\cite{ohnishi2021novel,picard2022change, guan2025DPI} as a unified framework; also see \cite{liu2026generalization} for differentially private algorithms.

More recently, information-theoretic generalization error bounds for quantum learning algorithms have been proposed~\cite{caro2024information, warsi2026generalization, rodriguez2026pac, dasgupta2026privacy}.
Learning from quantum data requires a richer description because quantum examples are processed through quantum operations and accessed through measurements~\cite{caro2024information, warsi2026generalization, heidari2021theoretical}.
In general, quantum learning includes both quantum models for classical data~\cite{biamonte2017quantum,havlicek2019supervised} and learning from quantum data, such as quantum-state learning~\cite{aaronson2007learnability} and learning from quantum example oracles~\cite{bshouty1998learning}.
We focus on the latter case.

By~\cite{caro2024information, warsi2026generalization}, a classical-quantum learning framework with generalization analysis has been studied, in which a classical sample indexes quantum data with training and testing subsystems, and the learner can produce classical and quantum hypotheses.
Warsi et al.~\cite{warsi2026generalization} adopted a true-loss definition based on an independent testing sample and a conditionally averaged quantum hypothesis, and derived bounds using quantum R\'enyi divergences and smooth max-information.
Also see~\cite{dasgupta2026privacy} for a global classical-quantum information measure via sandwiched quantum R\'enyi divergence and~\cite{rodriguez2026pac} for quantum PAC-Bayesian bounds.

In this paper, we adopt the classical-quantum learning framework of~\cite{warsi2026generalization} for high-probability generalization bounds, in which a classical sample $S$ indexes a quantum data state with training and testing subsystems, the learner performs a sample-dependent POVM on the training subsystem to produce a classical output $W$, and then applies a quantum channel to generate a quantum hypothesis state.
This training-testing bipartition separates the learning operation from loss evaluation without requiring the two subsystems to be independent.
The generalization error analysis can be divided into two parts: an outer classical change-of-measure step and an inner quantum tail-refinement estimate.
Our improvements come from refinements of these two parts, respectively.
We note that the latter refinement relies on the quantum hockey-stick divergence~\cite{hirche2024quantum}, for which related work can be found in~\cite{hirche2023quantum, liu2025layercake, hiai2026hockeystick, warsi2026ordering}.
Furthermore, we use two concrete examples to quantify the effective improvements from the two refinements: one based on a Bell-augmented QNN with stochastic model selection on a real dataset, and another based on a multi-tier channel in which we vary the rare-class mass.

\textbf{Organization}. 
Section~\ref{sec:setting} introduces our quantum learning model and related definitions.
Section~\ref{sec:classical} provides refined generalization bounds for the classical change-of-measure layer, for which the improvements are evaluated through two examples in Section~\ref{sec:experiments}.
Section~\ref{sec:quantum-hockey-correction} provides refinements for the quantum reference-tail layer, for which the improvements are evaluated again in Section~\ref{sec:quantum-example-revisit} by revisiting the two examples.

\section{Quantum Learning Model}
\label{sec:setting}

\begin{figure}[t]
\centering
\begin{tikzpicture}[
  font=\footnotesize,
  >=Latex,
  state/.style={draw, rounded corners=1pt, align=center,
                inner sep=3pt},
  learner/.style={state, densely dashed},
  flow/.style={-Latex, line width=.5pt},
  summary/.style={flow, densely dashed}
]
  \node (data) at (0,1.35) {$\rho(s)$};

  \node[learner, minimum height=1.25cm] (learner) at (2.,1.35)
    {Learner\\[2pt]
     $\{E_s(w)\}_{w\in\mathcal W}$\\[1pt]
     conditional channel};

  \node[state, minimum width=2.1cm] (post) at (4.9,1.35)
    {Classical hypothesis\\[-1pt]
     $W=w$\\[2pt]
     Post-learning state\\[-1pt]
     $\sigma(w,s)$};

  \node[align=center] (emp) at (7.45,1.35)
    {Empirical loss\\[3pt]$\widehat\ell_\rho(w,s)$};

  \node (fresh) at (0,-1.1) {$\bar S\sim P^n$};

  \node[state, minimum height=.85cm] (product) at (4.9,-1.1)
    {True-loss state\\[2pt]$\omega(w,\bar S)$};

  \node[align=center] (true) at (7.45,-1.1)
    {True loss\\[3pt]$\ell_\rho(w)$};
    
  \node[align=center] at (7.35,.06)
    {$\operatorname{gen}(w,s)$\\[3pt] $=\ell_\rho(w)-\widehat\ell_\rho(w,s)$};

  \draw[flow] (data.east) -- (learner.west);
  \draw[flow] (learner.east) -- (post.west);
  \draw[flow] (post.east) -- (emp.west);

  \draw[summary] (post.south) --
    node[left, font=\scriptsize] {$\sigma_{\mathrm{hyp}}(w)$}
    (product.north);
  \draw[flow] (fresh.east) -- (product.west);
  \draw[flow] (product.east) -- (true.west);
\end{tikzpicture}
\caption{Two loss evaluations in classical-quantum learning. The learner
acts on the training subsystem of $\rho(s)$ and produces a classical
hypothesis $W=w$ and conditional state $\sigma(w,s)$. The hypothesis
marginal is $\sigma_{\mathrm{hyp}}(w)
=\mathbf E_{S\mid W=w}\operatorname{Tr}_{\mathrm{te}}\sigma(w,S)$.
For an independent test sample $\bar S\sim P^n$, the true-loss state is
$\omega(w,\bar s):=\rho_{\mathrm{te}}(\bar s)\otimes
\sigma_{\mathrm{hyp}}(w)$.}
\label{fig:cq-learning}
\end{figure}
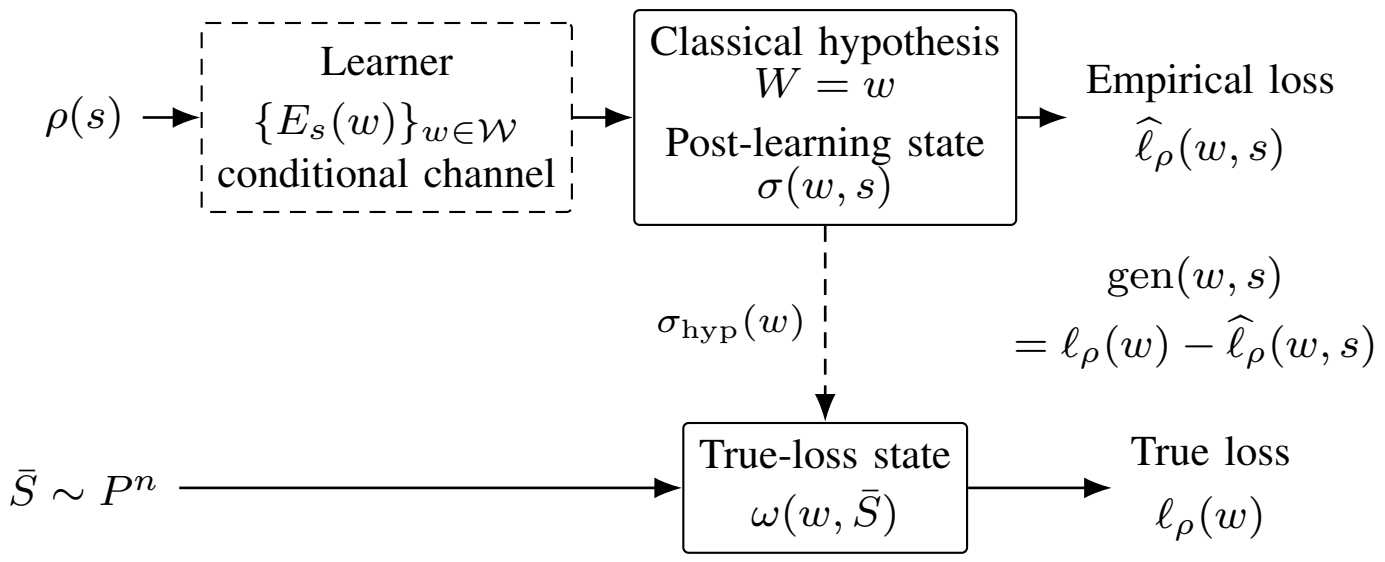

We introduce the classical-quantum learning model considered in~\cite{caro2024information,warsi2026generalization}, as illustrated in Fig.~\ref{fig:cq-learning}, where a quantum learning algorithm processes quantum data indexed by classical training samples and produces classical and quantum hypotheses. 
We later refine the generalization bounds of~\cite{warsi2026generalization} through two layers, one is classical and another is quantum.

\subsection{From Classical to Quantum Learning}

In classical supervised learning~\cite{russo2016controlling, xu2017information}, let $S = (Z_1,\ldots,Z_n)\sim P^n$ be the training sample, where $Z_i\stackrel{\mathrm{i.i.d.}}{\sim} P$. 
A randomized learning algorithm produces a classical \emph{hypothesis} $W\in\mathcal W$ according to a the induced distribution $P_{W|S}$. 
For a loss function $\ell:\mathcal W\times\mathcal Z\to\mathbb R$, the empirical loss and population loss are defined by $\widehat l_s(w):=\frac{1}{n} \sum_{i=1}^n\ell(w,z_i)$ and $l(w):=\mathbf E_{Z\sim P}\ell(w,Z)$, respectively. 
Fixing $w$, the \emph{generalization error} is defined by $l(w)-\widehat l_s(w)$. 
Information-theoretic generalization bounds control the error by quantifying the dependence between $S$ and $W$~\cite{russo2016controlling, xu2017information, esposito2021generalization, liu2026tighter}.

In quantum learning, the learning algorithm retains a quantum hypothesis that depends on the training sample and remains correlated with the quantum systems used to evaluate the loss. 
Our framework~\cite{caro2024information,warsi2026generalization} accommodates both classical and quantum hypotheses and captures the resulting classical and quantum dependencies relevant to generalization: conditioned on $S=s$, the learner receives a quantum data state $\rho(s)$ on the test-training bipartition $\mathcal H_{\mathrm{te}}\otimes\mathcal H_{\mathrm{tr}}$. 
The two subsystems may be correlated or entangled. 
We write $\rho_{\mathrm{tr}}(s):=\Tr_{\mathrm{te}}\rho(s)$ and $\rho_{\mathrm{te}}(s):=\Tr_{\mathrm{tr}}\rho(s)$ for their marginals.

A quantum learner acts on the training subsystem and produces a classical output $W\in\mathcal W$ by a possibly sample-dependent POVM $\{E_s(w)\}_{w\in\mathcal W}$, and induces a channel $P_{W| S}(w| s) :=\Tr \left[E_s(w)\rho_{\mathrm{tr}}(s)\right]$. 
After producing $w$, the learner may apply a conditional quantum channel to the training subsystem to obtain a retained quantum hypothesis.
$\sigma (w,s)$ denotes the resulting joint state of the testing and hypothesis systems.\footnote{As in \cite{warsi2026generalization}, we fix a measurable extension to pairs with $P_{W| S}(w| s)=0$, so that fixed-$w$ reference expectations under $P^n$ are well defined.}
The hypothesis marginal is $\sigma_{\mathrm{hyp}}(w,s) :=\Tr_{\mathrm{te}}\sigma (w,s)$. 
Fixing the outcome $w$ does not in general make the retained quantum hypothesis independent of $s$.

\subsection{Losses and Generalization} 

Similar to~\cite{warsi2026generalization}, we assume the loss is $\tau$-sub-Gaussian. 
Let $\widehat L(w,s)$ be a Hermitian loss observable on the post-learning test-hypothesis system. 
Its expectation under the actual post-learning state defines the \emph{empirical loss}
\begin{equation}
\widehat\ell_\rho(w,s)
:=\Tr \big[\widehat L(w,s)\sigma (w,s)\big].
\label{eq:empirical-loss}
\end{equation}

We adopt the true loss in \cite{warsi2026generalization}. 
Let $\bar S\sim P^n$ be a fresh sample independent of the training sample and learning output. 
For every $w\in\supp(P_W)$, define the averaged hypothesis state $\sigma_{\mathrm{hyp}}(w) :=\mathbf E_{S\sim P_{S| W=w}} \left[\sigma_{\mathrm{hyp}}(w,S)\right]$ and the \emph{true loss} is
\begin{equation}
\ell_\rho(w)
:=\mathbf E_{\bar S\sim P^n}
\Tr \big[
\widehat L(w,\bar S)
\left(\rho_{\mathrm{te}}(\bar S)\otimes
\sigma_{\mathrm{hyp}}(w)\right)
\big],
\label{eq:true-loss}
\end{equation}
where conditional average is determined by the given learning algorithm. 
Compared to \cite{caro2024information}, the definition \eqref{eq:true-loss} is averaged over the training samples conditioned on $W=w$, rather than evaluated at the same fresh sample as the testing state. 
Thus, the testing sample and the quantum hypothesis appearing in the true-loss product state are decoupled.

We denote $\omega(w,s) := \rho_{\mathrm{te}}(s)\otimes\sigma_{\mathrm{hyp}}(w)$; \eqref{eq:empirical-loss} and~\eqref{eq:true-loss} compare the expectation of the loss observable under $\sigma (w,s)$ and $\omega(w,s)$, respectively. 
Define the \emph{single-draw generalization} by 
\begin{equation}
\operatorname{gen}(w,s)
:=\ell_\rho(w)-\widehat\ell_\rho(w,s).
\label{eq:gen-definition}
\end{equation}
In this paper, we focus on the \emph{high-probability generalization bound} \cite{warsi2026generalization, esposito2021generalization, liu2026tighter, issa2023generalization}, i.e., we seek a \emph{radius} $r(\delta)$ satisfying 
\[
\Pr \left\{\left|\operatorname{gen}(W,S)\right|
> r(\delta)\right\}\leq \delta.
\]

\subsection{Reference Tails}
\label{subsec:reference-tails}

Similar to \cite{warsi2026generalization}, we separate the generalization error analysis into two layers. 
The \emph{inner quantum layer} bounds the error for each fixed hypothesis $w$ under $P^n$, and accounts for the quantum-state dependencies in the loss and the concentration of the empirical loss. 
The \emph{outer classical layer} then transfers the bound to the actual law $P_{WS}$, accounting for the dependence between the training sample $S$ and the hypothesis $W$.

Define $E_\epsilon: = \{(w,s):|\operatorname{gen}(w,s)|>\epsilon\}$ and $E_{\epsilon,w} := \{s:|\operatorname{gen}(w,s)|>\epsilon\}$. In the inner layer, a \emph{quantum correction} is needed since the empirical and true losses are evaluated under different quantum states. Define $m_w:=\mathbf E_{S\sim P^n}[\widehat\ell_\rho(w,S)]$ and $b_w:=\ell_\rho(w)-m_w$. By~\eqref{eq:empirical-loss} and~\eqref{eq:true-loss}, we have
\begin{equation}
\begin{aligned}
&b_w
=\mathbf E_{S\sim P^n}\Tr\left[
\widehat L(w,S)\big(\omega(w,S)-\sigma(w,S)\big)\right],\\
&\operatorname{gen}(w,S)
=b_w+m_w-\widehat\ell_\rho(w,S).
\end{aligned}
\label{eq:fixed-hypothesis-decomposition}
\end{equation}
Here, $b_w$ captures quantum correlations between the testing and hypothesis systems, as well as the possible dependence of the quantum hypothesis on $S$ even for fixed $w$.
Controlling $|b_w|$ gives the quantum correction.
The decomposition~\eqref{eq:fixed-hypothesis-decomposition} thus suggests two refinements: a tighter quantum correction and a sharper concentration bound for the fixed-$w$ empirical loss.

We use the reference-tail estimate of \cite[Theorem~4]{warsi2026generalization}.
For $\alpha\in(0,1)$, let $c_1(\alpha,w)$ denote the quantum R\'enyi-divergence bound on $|b_w|$ derived therein.
We consider the correction term
\[
c^\star:=
\inf_{\alpha\in(0,1)}
\sup_{w\in\supp(P_W)}c_1(\alpha,w).
\]

Assume $c^\star<\infty$ and let $\tau$ be the sub-Gaussianity parameter, 
\begin{equation}
 \sup_{w}P^n(E_{\epsilon,w})
 \hspace{-1pt}\leq\hspace{-1pt}\theta_\epsilon\hspace{-1pt}
 :=\hspace{-1pt}\min \big\{\hspace{-1pt}1, 2\exp \big(\hspace{-1pt}
 -\hspace{-1pt}\frac{n[(\epsilon-c^\star)_+]^2}{2\tau^2}\hspace{-1pt}\big)\big\}.
 \label{eq:uniform-fiber-tail}
\end{equation}

For an auxiliary law $R_W$ such that $R_W\ll P_W$, define $Q_R:=P^nR_W$, under which $S,W$ are independent.
By~\eqref{eq:uniform-fiber-tail},
\begin{equation}
Q_R(E_\epsilon)
=\mathbf E_{W\sim R_W}P^n(E_{\epsilon,W})
\leq\theta_\epsilon.
\label{eq:aux-reference-tail}
\end{equation}
The goal is to bound $P_{WS}(E_\epsilon)$ by $\delta$ for the smallest $\epsilon$.
We first refine the outer classical change-of-measure step from $Q_R$ to $P_{WS}$ in Section~\ref{sec:classical}.
We then improve the inner reference-tail estimate using quantum hockey-stick divergence in Section~\ref{sec:quantum-hockey-correction}.

\section{Classical Change-of-Measure Refinements}
\label{sec:classical}

We first refine the change-of-measure step, retaining the same quantum correction $c^\star$. 
We utilize a simple yet powerful tool, namely the data processing inequality (DPI) that has been recently revisited for generalization bounds \cite{guan2025DPI, liu2026tighter}.

Fix $\epsilon>0$ and auxiliary $R_W$; let $Q_R:=P^nR_W$.
Define $p:=P_{WS}(E_\epsilon)$ and $q_R:=Q_R(E_\epsilon) =\mathbf E_{W\sim R_W}P^n(E_{\epsilon,W})$. 
By~\eqref{eq:uniform-fiber-tail}, we have $q_R\leq\theta_\epsilon$.
More generally, if $P^n(E_{\epsilon,w})\leq\vartheta_w(\epsilon)$,
then $q_R\leq\Theta_R(\epsilon) :=\mathbf E_{W\sim R_W}[\vartheta_W(\epsilon)]$. 
This hypothesis-dependent form will be used in our quantum  refinements in Section \ref{sec:quantum-hockey-correction}.

Warsi et al. \cite{warsi2026generalization} take $R_W=P_W$ and use R\'enyi divergence and H\"older's inequality to obtain $p\leq e^{\frac{\beta-1}{\beta}J_\beta}q_R^{\frac{\beta-1}{\beta}}$ where $J_\beta:=D_\beta(P_{WS}\Vert P^nP_W)$, $\beta>1$ and another bound using smooth-max information.
Here we derive bounds based on $f$-divergences and Sibson information, with hockey-stick divergence and maximal leakage as special cases, respectively.

\subsection{Generalization Bounds via $f$-Divergences}
\label{sec:classical-f-divergences}

Let $f:(0,\infty)\to\mathbb R$ be strictly convex and continuous, $f(1)=0$, and $D_f$ denotes the $f$-divergence. 
For $u,v\in[0,1]$, define $d_f(u\Vert v) := D_f\bigl(\operatorname{Ber}(u)\Vert\operatorname{Ber}(v)\bigr)$. 
For $\theta\in[0,1]$ and $J\geq 0$, define $\mathfrak R_f(\theta,J) := \sup\{u\in[\theta,1]:d_f(u\Vert\theta)\leq J\}$. 

Rather than using H\"older's inequality~\cite{warsi2026generalization}, motivated by~\cite{liu2026tighter}, we apply DPI to the indicator event $(w,s)\mapsto \mathbf{1}\{(w,s)\in E_\epsilon\}$ and obtain $D_f(P_{WS}\Vert Q_R) \geq d_f(p\Vert q_R)$. 
Together with  $q_R\leq\theta_\epsilon$, this yields an upper bound on $p$. 
This step retains the probabilities of both $E_\epsilon$ and its complement and gives: 
\begin{theorem}
\label{thm:exact-f-outer}
Let $R_W$ satisfy $\supp(R_W)=\supp(P_W)$, and set $Q_R:=P^nR_W, J_f(R_W):=D_f(P_{WS}\Vert Q_R)$. 
Under the reference-tail estimate~\eqref{eq:aux-reference-tail},
for every $\epsilon>0$,
\begin{equation}
P_{WS}(E_\epsilon)
\leq
\mathfrak R_f\bigl(\theta_\epsilon,J_f(R_W)\bigr).
\label{eq:exact-f-event-bound}
\end{equation}
If $d_f(\delta\Vert q)=J_f(R_W)$ admits a solution  $q_f^\star(\delta,J_f(R_W))\in(0,\delta]$ for $\delta\in(0,1)$, then we have 
\[
\Pr\Big\{
|\operatorname{gen}(W,S)|
>
c^\star+
\sqrt{
\frac{2\tau^2}{n}
\log\big(
\frac{2}{
q_f^\star(\delta,J_f(R_W))
}
\big)}
\Big\}
\leq \delta.
\]
\end{theorem}

The proof can be found in Appendix \ref{app::exact-f-outer}. 
Specializations to several common $f$-divergences are given in Appendix~\ref{app:special-f}.\footnote{We treat the hockey-stick divergence separately as $f_\gamma(t)=(t-\gamma)_+$ is not strictly convex. This is a minor issue and does not affect our main results.} 

For $\gamma\geq1$, define $E_\gamma(P\Vert Q) := \sup_A\{P(A)-\gamma Q(A)\}$ and let $\Delta_\gamma(R_W) := E_\gamma(P_{WS}\Vert P^nR_W)$. Applying it to $E_\epsilon$ gives
%Applying its defining inequality to $E_\epsilon$ gives
\[
P_{WS}(E_\epsilon)
\leq
\gamma Q_R(E_\epsilon)+\Delta_\gamma(R_W)
\leq
\gamma\theta_\epsilon+\Delta_\gamma(R_W).
\]
Consequently, if $\Delta_\gamma(R_W)<\delta$, then
\[
\Pr\Big\{
|\operatorname{gen}(W,S)|
>
c^\star+
\sqrt{
\frac{2\tau^2}{n}
\log \big(
\frac{2\gamma}{
\delta-\Delta_\gamma(R_W)
}
\big)}
\Big\}
\leq\delta.
\]
The radius may be minimized jointly over $\gamma\geq1$ and $R_W$.

\begin{remark}
    The same DPI step can also sharpen the R\'enyi-divergence bounds of~\cite{warsi2026generalization}. 
    We omit this specialization due to space limitations, as the underlying argument is analogous.
\end{remark}

\subsection{Sibson--R\'enyi Information and Maximal Leakage}
\label{sec:Maximal-Leakage}

We also consider an alternative class of information measures. 
For finite $\mathcal W$ and $1<\beta<\infty$, define
 $
I_\beta^{\mathrm{Sib}}(S;W)
:=
\inf_{R_W}
D_\beta(P_{WS}\Vert Q_R),$
where $D_\beta(P\Vert Q)$ denotes the R\'enyi divergence of order  $\beta>1$,  $Q_R=R_W\otimes P^n$ and the infimum is over laws with
$\supp(R_W)=\supp(P_W)$. 
We also know 
\[
I_\infty^{\mathrm{Sib}}(S;W)
=
\mathcal L(S\to W)
:=
\log\sum_{w\in\mathcal W}
\operatorname*{ess sup}_{s\sim P^n}
P_{W\mid S}(w\mid s)
\]
which gives the maximal leakage \cite{issa2016operational}. 

Let $d_\beta(u\Vert v) :=
\frac{1}{\beta-1}
\log \left[
u^\beta v^{1-\beta}
+(1-u)^\beta(1-v)^{1-\beta}
\right]$ for $v\in(0,1)$. 
For $\theta\in(0,1]$, $J\geq0$ and $1<\beta<\infty$, define
 $
\mathfrak R_\beta(\theta,J)
:=
\sup\{u\in[\theta,1]:d_\beta(u\Vert\theta)\leq J\}$. 
We have:
\begin{theorem}
\label{thm:exact-sibson}
\label{thm:maximal-leakage}
For finite $\mathcal W$  and if the uniform reference-tail estimate~\eqref{eq:uniform-fiber-tail}
holds, for every $1<\beta<\infty$ and $\epsilon>0$,
\begin{equation}
P_{WS}(E_\epsilon)
\leq
\mathfrak R_\beta\bigl(
\theta_\epsilon,I_\beta^{\mathrm{Sib}}(S;W)
\bigr).
\label{eq:sibson-event-bound}
\end{equation}
Consequently, for every $\delta\in(0,1)$, $J\geq0$, let
$q_\beta^\star(\delta,J)\in(0,\delta]$
be the unique solution of $d_\beta\bigl(\delta\Vert q_\beta^\star(\delta,J)\bigr)=J$, we have
\begin{equation}
\Pr \left\{
|\operatorname{gen}(W,S)|
> c^\star+
\sqrt{\frac{2\tau^2}{n}
\log\frac{2}{
q_\beta^\star\bigl(
\delta,I_\beta^{\mathrm{Sib}}(S;W)
\bigr)}}
\right\}
\leq\delta,
\label{eq:sibson-highprob}
\end{equation}

At the infinite-order endpoint,
$I_\beta^{\mathrm{Sib}}(S;W)\to
\mathcal L(S\to W)$, and the event bound becomes $P_{WS}(E_\epsilon) \leq \min\{1,e^{\mathcal L(S\to W)}\theta_\epsilon\}$. 
Hence for every $\delta\in(0,1)$,
\begin{equation}
\Pr \left\{
|\operatorname{gen}(W,S)|
> c^\star+
\sqrt{\frac{2\tau^2}{n}
\left(
\mathcal L(S\to W)+\log\frac{2}{\delta}
\right)}
\right\}
\leq \delta,
\label{eq:maximal-leakage-highprob}
\end{equation}
\end{theorem}

% \begin{corollary}[General output space]
% \label{cor:maximal-leakage-general}
% Suppose $\mathcal W$ is a standard Borel space,
% $P_{WS}\ll P_W\otimes P^n$, and the conditional density below
% has a measurable version. Define
% \[
% \mathcal L(S\to W)
% :=
% \log\int_{\mathcal W}
% \operatorname*{ess sup}_{s\sim P^n}
% \frac{\mathrm dP_{S\mid W=w}}{\mathrm dP^n}(s)
%  P_W(\mathrm dw),
% \]
% and assume $\mathcal L(S\to W)<\infty$. If
% $P^n(E_{\epsilon,w})\leq\theta_\epsilon$ for
% $P_W$-almost every $w$ and every $\epsilon>0$, then
% \eqref{eq:maximal-leakage-event-bound} and
% \eqref{eq:maximal-leakage-highprob} remain valid with this
% definition of $\mathcal L(S\to W)$.
% \end{corollary}

% The proof is in Appendix~\ref{app:Maximal-Leakage}. This bound preserves the full exponential reference-tail exponent and the coefficient one on $\log(1/\delta)$. It also has the post-processing and operational guessing interpretation of maximal leakage~\cite{esposito2021generalization,issa2016operational}. 

\section{Examples}
\label{sec:experiments} 

We illustrate the improvement from the classical change-of-measure refinements of Section~\ref{sec:classical} using two quantum-learning examples with $c^\star>0$. 
In both examples, the quantum states and loss observable are chosen so that $c^\star$ can be evaluated explicitly. 
All bounds use the same quantum correction and the uniform reference tail~\eqref{eq:uniform-fiber-tail}; only the outer change-of-measure inequality differs. 
We will later refine the quantum layer and revisit the examples again in Section \ref{sec:quantum-hockey-correction} and \ref{sec:quantum-example-revisit}.

We first present the common quantum structure of the two examples. 
Let $S=(Z_1,\ldots,Z_n)\sim P^n$ and $P_{W|S}$ be a learning algorithm to be specified. 
Let $b:\mathcal Z\to\{0,1\}$ encode a binary property of $z$. 
\[
 |\Phi_b\rangle:=(I_2\otimes X^b)
 \frac{|00\rangle+|11\rangle}{\sqrt2},\qquad
 \Phi_b:=|\Phi_b\rangle\langle\Phi_b|.
\]
For each  $i$, let  $T_i$ and  $R_i$ denote the test and training qubits, respectively.
Conditioned on $s=(z_1,\ldots,z_n)$, the quantum data consist of $n$ test-training pairs, $\rho(s)=\bigotimes_{i=1}^n\Phi_{b(z_i)}^{T_iR_i}$. The learner uses the valid sample-dependent POVM $E_s(w)=P_{W|S}(w|s)I_{R^n}$ and retains each $R_i$ as a hypothesis qubit $H_i$. Thus the induced classical channel is $P_{W|S}$, while the actual and decoupled states are $\sigma(w,s) = \bigotimes_{i=1}^n\Phi_{b(z_i)}^{T_iH_i}$ and $\omega(w,s)=\left({I_4}/{4}\right)^{\otimes n}$. 
Write $\ell_0(w,z)\in[0,1]$ for its numerical task loss, distinguishing it from the quantum loss observable below. 
For $0<\lambda<1$, define the local quantum loss and its sample average by
\begin{equation}
 \begin{aligned}
 L_\lambda(w,z)&=(1-\lambda)\ell_0(w,z)I_4
                 +\lambda(I_4-\Phi_{b(z)}),\\
 \widehat L_\lambda(w,s)&=\frac1n\sum_{i=1}^n
               L_\lambda^{T_iH_i}(w,z_i),
 \end{aligned}
 \label{eq:example-bell-loss}
\end{equation}
where each summand acts as the identity on the other pairs. Since
$\Tr[(I_4-\Phi_b)\Phi_b]=0$ and
$\Tr[(I_4-\Phi_b)I_4/4]=3/4$, writing
$\widehat\ell_0(w,s)=n^{-1}\sum_i\ell_0(w,z_i)$ and
$\ell_0(w)=\mathbf E_{Z\sim P}[\ell_0(w,Z)]$ gives
\begin{equation}
 \begin{aligned}
 \widehat\ell_{\rho,\lambda}(w,s)
   &=(1-\lambda)\widehat\ell_0(w,s),\\
 \ell_{\rho,\lambda}(w)
   &=(1-\lambda)\ell_0(w)+\frac{3\lambda}{4},\\
 \operatorname{gen}_\lambda(w,s)
   &=(1-\lambda)\bigl(\ell_0(w)-\widehat\ell_0(w,s)\bigr)
     +\frac{3\lambda}{4}.
 \end{aligned}
 \label{eq:example-loss-transform}
\end{equation}
The difference between the actual and decoupled quantum states contributes a nonzero bias $3\lambda/4$. Moreover, both one-qubit marginals of $\Phi_b$ equal $I_2/2$, so the hypothesis-marginal term in Warsi's correction vanishes; $\overline D_\alpha(\sigma(w,s)\Vert\omega(w,s))=n\log4$ for $0<\alpha<1$. The loss observable has local spectral width $\lambda$, and the fixed-$w$ empirical loss is an average of $[0,1-\lambda]$-valued random variables. Hence
\begin{equation}
 \mu_\lambda=\frac{\lambda}{2},\qquad
 c^\star=\lambda\sqrt{\log2}>0,\qquad
 \tau_\lambda=\frac{1-\lambda}{2}.
 \label{eq:example-positive-cstar}
\end{equation}
We fix $\lambda=0.05$ and $\delta=0.05$ in both examples, giving
$c^\star=0.041628$ and $\tau_\lambda=0.475$.

\subsection{Bell-Augmented QNN Selection}
\label{subsec:qnn-bell-classical}

We use the Breast Cancer Wisconsin Diagnostic dataset (569 labeled observations). 
We reserve $256$ observations for constructing a set of $K=64$ fixed two-layer, single-qubit data-reuploading QNN classifiers, and take $P$ to be the uniform distribution on the remaining $313$ observations. 
An independent sample $S\sim P^{16}$ is used to select a classifier. For $z=(x,y)$, where $x\in\mathbb R^2$ is obtained by standardization and PCA fitted on the design split, and $y\in\{0,1\}$, let $p_w(1|x)$ be the predicted class-one probability of candidate $w$. We use the Brier task loss and Bell-state encoding
\begin{equation}
 \ell_0(w,z)=\bigl(p_w(1|x)-y\bigr)^2,\qquad b(z)=y.
\end{equation}
With the uniform prior $\pi(w)=1/K$, the learning channel is the Gibbs selector
\begin{equation}
 P_{W|S}(w|s)=
 \frac{\pi(w)\exp[-\eta n\widehat\ell_{\rho,\lambda}(w,s)]}
 {\sum_{v\in\mathcal W}\pi(v)
 \exp[-\eta n\widehat\ell_{\rho,\lambda}(v,s)]},
 \label{eq:example-qnn-selector}
\end{equation}
where $\eta=1.52737$. 
At confidence $95\%$, the estimated generalization radii are $r_{\mathrm{W4}}=0.460103$ and $r_{\mathrm{W5}}=0.424858$ for Warsi's Theorems~4 and~5, while our hockey-stick bound gives $r_{\mathrm{HS}}=0.406428$. 
\begin{figure}[t]
 \centering
 \ifshortver
 \includegraphics[width=.7\linewidth]
 {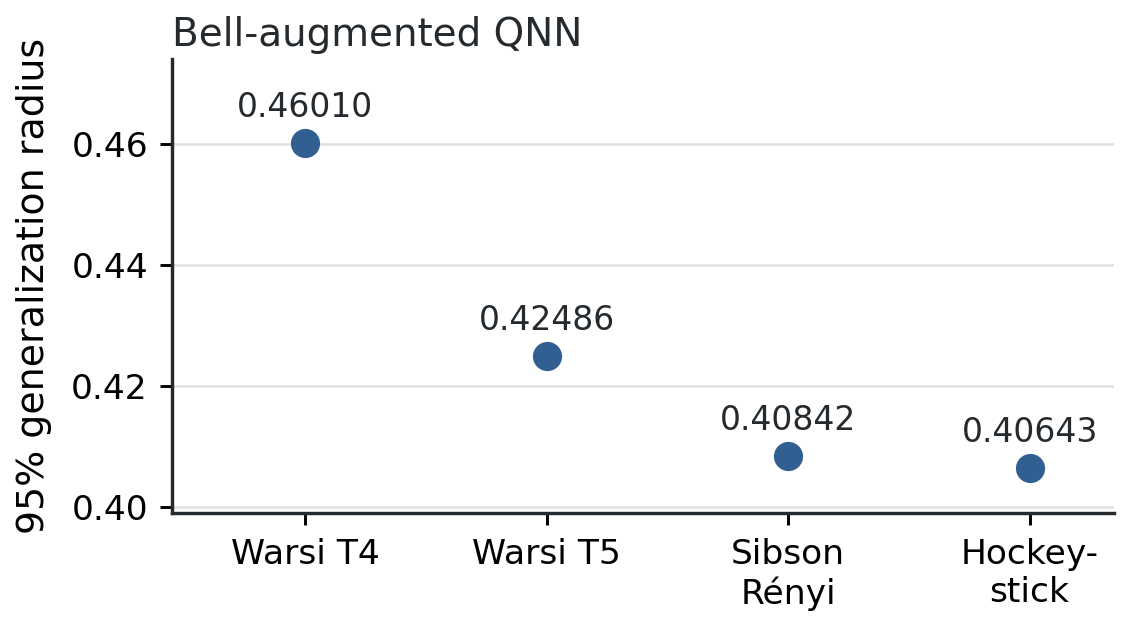}
 \else
 \includegraphics[width=.5\linewidth]
 {Figure/fig_revised/qnn_cstar_positive.png}
 \fi
 \caption{Bell-augmented QNN selection ($n=16$, $\delta=0.05$, $c^\star=0.041628$). The bounds differ only in the classical change-of-measure step.}
 \label{fig:qnn-cstar-positive}
\end{figure}

\subsection{Multi-Tier Randomized-Reveal Channel}
\label{subsec:multitier-bell-classical}
Let $Z_i\in\{0,\ldots,8\}$ be i.i.d. with
$P(Z_i=0)=1-m$ and $P(Z_i=j)=ma_j$ for $1\leq j\leq8$,
where $a_j=\frac{0.7^{j-1}}{\sum_{k=1}^8 0.7^{k-1}}$.
For $s=(z_1,\ldots,z_n)$, define a randomized classifier
$W\in\{0,\ldots,8\}$ by
\begin{equation}
P_{W|S}(w|s)=
\begin{cases}
u_w, & z_1=0,\\
(1-\eta_{z_1})u_w+\eta_{z_1}\mathbf1\{w=z_1\},
& z_1\geq 1.
\end{cases}
\label{eq:example-multitier-channel}
\end{equation}
where $u=(0.4,0.075,\ldots,0.075)$ and
$(\eta_1,\ldots,\eta_8)
=(0.20,0.28,0.36,0.44,0.70,0.80,0.90,0.97)$.
We use $\ell_0(w,z)=\mathbf1\{w\neq z\}$ and
$b(z)=\mathbf1\{z\neq0\}$ in~\eqref{eq:example-bell-loss}.
We take $n=100$.

\begin{figure}[t]
 \centering
 \ifshortver
 \includegraphics[width=.8\linewidth]{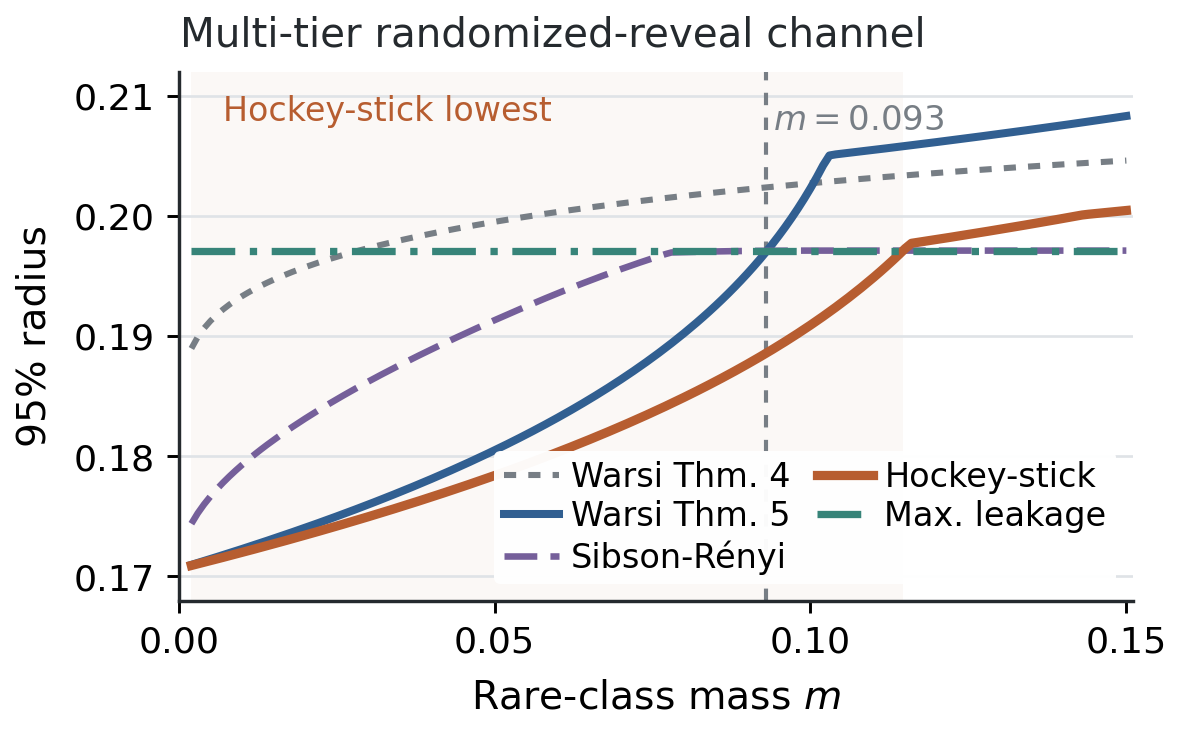}
 \else
 \includegraphics[width=.5\linewidth]{Figure/fig_revised/multitier_cstar_positive.png}
 \fi
 \caption{Multi-tier randomized-reveal channel ($n=100$, $\delta=0.05$, $c^\star=0.041628$). All methods share the same quantum reference-tail estimate.}
 \label{fig:multi-cstar-positive}
\end{figure}

We evaluate the bounds by enumerating this $9\times9$ joint law. At $m=0.093$, Warsi's Theorems~4 and~5 give $r_{\mathrm{W4}}=0.202362$ and $r_{\mathrm{W5}}=0.197013$, respectively, whereas our hockey-stick bound gives $r_{\mathrm{HS}}=0.188575$. 
On the evaluated grid, hockey-stick gives the smallest displayed radius for $m\in[0.002,0.113]$; see Fig.~\ref{fig:multi-cstar-positive}.

\section{Quantum Reference-Tail Refinements}
\label{sec:quantum-hockey-correction}

Section \ref{sec:classical} improves the classical layer while retaining the quantum correction $c^\star$ in~\eqref{eq:uniform-fiber-tail}. 
In this section, we refine the quantum layer. 
Recall~\eqref{eq:fixed-hypothesis-decomposition} gives $\operatorname{gen}(w,S)=b_w + m_w-\widehat\ell_\rho(w,S)$, and a sharper bound on the quantum bias $b_w$ yields a sharper reference tail. 
We focus on a loss-sensitive correction utilizing the quantum hockey-stick divergence \cite{hirche2024quantum}.

\subsection{Quantum Hockey-Stick Divergence}

For density operators $\omega,\sigma$ and $\gamma\geq 1$, define the quantum hockey-stick divergence~\cite{hirche2024quantum} by
\[
\mathsf H_\gamma(\omega\Vert\sigma)
:=
\Tr[(\omega-\gamma\sigma)_+]
=
\sup\nolimits_{0\preceq M\preceq I}
\Tr[M(\omega-\gamma\sigma)].
\]
The variational representation gives a directional comparison that depends on the particular loss observable, rather than only on the distance between the two states.

\begin{lemma}
\label{lem:new-loss-quantum-hs}
Let $\omega,\sigma$ be density operators and let
$L=aI+dM$, where $d\geq0$ and $0\preceq M\preceq I$. Then
\begin{align*}
\Tr[L(\omega-\sigma)]
&\leq
d\inf_{\gamma\geq 1}
\left\{
\mathsf H_\gamma(\omega\Vert\sigma)
+(\gamma-1)\Tr[M\sigma]
\right\},\\
\Tr[L(\sigma-\omega)]
&\leq
d\inf_{\gamma\geq 1}
\left\{
\mathsf H_\gamma(\sigma \Vert \omega)
+(\gamma-1)\Tr[M\omega]
\right\}.
\end{align*}
\end{lemma}

The proof is in Appendix \ref{app::new-loss-quantum-hs}.  
For the loss observable, write
\begin{equation}
\widehat L(w,s)
= a(w,s)I + d(w,s)M(w,s)
\label{eq:new-loss-effect-decomposition}
\end{equation}
where $d(w,s)\geq0$ and $0\preceq M(w,s)\preceq I$. 
For a bounded Hermitian loss, this decomposition can be obtained by normalizing its spectral range. 
Define
\begin{align*}
B_{\mathrm{QHS}}^+(w)
:= &
\mathbf E_{S\sim P^n}
\big[
d(w,S)
\inf_{\gamma\geq 1}
\big\{
\mathsf H_\gamma \left(
\omega(w,S)\Vert\sigma(w,S)
\right)
\nonumber\\ 
&\qquad 
+(\gamma-1)
\Tr \left[M(w,S)\sigma(w,S)\right]
\big\}
\big],
\end{align*}
and define $B_{\mathrm{QHS}}^-(w)$ by switching $\omega(w,S)$ and $\sigma(w,S)$. 
Here $B_{\mathrm{QHS}}^+(w)$ shifts the lower empirical-loss tail corresponding to $\operatorname{gen}(w,S)>\epsilon$, and $B_{\mathrm{QHS}}^-(w)$ shifts the upper tail corresponding to $\operatorname{gen}(w,S)<-\epsilon$. 
We then have the following result.

\begin{proposition}
\label{prop:new-quantum-hs-correction}
Under~\eqref{eq:new-loss-effect-decomposition}, we have
\begin{equation}
-B_{\mathrm{QHS}}^-(w)
\leq
\ell_\rho(w)-m_w
\leq
B_{\mathrm{QHS}}^+(w).
\label{eq:new-quantum-bias-interval}
\end{equation}
\end{proposition}

It is proved by applying Lemma~\ref{lem:new-loss-quantum-hs} pointwise to $\omega(w,S)$, $\sigma(w,S)$, and $\widehat L(w,S)$, and averaging over $S\sim P^n$.

The correction is loss-sensitive since it depends on both the state pair and the loss effect $M(w,s)$ through its acceptance probability under the reference state.

\ifshortver
\else
\begin{remark}
Variance-sensitive state-comparison inequalities can provide complementary corrections. For example, the SLD-type quantum Hammersley--Chapman--Robbins inequality~\cite{tsuda2005quantum} implies, for a full-rank reference state $\omega$,
\[
\left|\Tr[L(\sigma-\omega)]\right|
\leq
\sqrt{
\operatorname{Var}_{\omega}(L) 
\chi_{\mathrm{SLD}}^2(\sigma\Vert\omega)
}.
\]
Applied pointwise and averaged over $S$, this yields an alternative two-sided bound on $|b_w|$. Such a correction may be useful when the loss variance is small, but it generally requires stronger support conditions. 
\end{remark}
\fi

\subsection{Refined Reference Tail}

To get high-probability bound from \eqref{eq:new-quantum-bias-interval}, assume for fixed $w$, $\widehat\ell_\rho(w,S) = \frac{1}{n}\sum_{i=1}^n X_w(Z_i)$ for $Z_i\stackrel{\mathrm{i.i.d.}}{\sim}P$. 
Set $m_w:=\mathbf E[X_w(Z)]$ and, for $u\geq0$, let $\psi_w^+(u) := \log\mathbf E e^{u(X_w(Z)-m_w)}$ and $\psi_w^-(u) := \log\mathbf E e^{u(m_w-X_w(Z))}$ with one-sided Chernoff rate functions $I_w^\pm(x):=\sup_{u\geq0}\{ux-\psi_w^\pm(u)\}$.

\begin{theorem}
\label{thm:new-exact-quantum-reference-tail}
For
$\epsilon>
\max\{B_{\mathrm{QHS}}^+(w),B_{\mathrm{QHS}}^-(w)\}$, define
\begin{align*}
\theta_w^{\mathrm{ref}}(\epsilon)
\hspace{-1pt} := \hspace{-1pt}
\min\big\{\hspace{-1pt}1, \hspace{-1pt}
e^{-nI_w^- \big(
\epsilon-B_{\mathrm{QHS}}^+(w)
\big)}+
e^{-nI_w^+ \big(
\epsilon-B_{\mathrm{QHS}}^-(w)
\big)}\hspace{-1pt}
\big\}.
\end{align*}
Then we have $P^n(E_{\epsilon,w})\leq\theta_w^{\mathrm{ref}}(\epsilon)$. 
For auxiliary $R_W$, define $\Theta_R(\epsilon) :=\mathbf E_{W\sim R_W} \left[\theta_W^{\mathrm{ref}}(\epsilon)\right]$, and then for every $\Gamma\geq 1$,
\begin{equation}
P_{WS}(E_\epsilon)
\leq
\Gamma\Theta_R(\epsilon)
+
E_\Gamma \left(
P_{WS}\Vert P^nR_W
\right).
\label{eq:new-refined-classical-hs}
\end{equation}
\end{theorem}
It is proved in Appendix \ref{app::new-exact-quantum-reference-tail}. 
By finding a smaller $\epsilon$ for which the right-hand side of \eqref{eq:new-refined-classical-hs} is at most $\delta$, we obtain a tighter generalization radius.
The bounds from Section~\ref{sec:classical} apply with the uniform reference tail $\theta_\epsilon$ replaced by $\Theta_R(\epsilon)$.

If $X_w\in[0,1]$ and
$B_{\mathrm{QHS}}^\pm(w)\leq B(w)$, Hoeffding gives $P^n(E_{\epsilon,w})\leq\min\big\{1, 2e^{-2n(\epsilon-B(w))^2}\big\}$ for $\epsilon>B(w)$; 
hence the quantum hockey-stick analysis can replace the uniform correction $c^\star$ by a loss- and hypothesis-dependent correction before the classical change-of-measure machinery.

\section{Examples Revisited}
\label{sec:quantum-example-revisit}

We revisit the two examples in Section~\ref{sec:experiments} to evaluate the additional improvement from Section~\ref{sec:quantum-hockey-correction}. 
The quantum states, losses, learning channels, and positive Warsi
correction  $c^\star=\lambda\sqrt{\log2}=0.041628$ with
 $\lambda=0.05$ remain unchanged.

Recall the Bell-augmented loss in~\eqref{eq:example-bell-loss}. For each pair, take $M_b=I_4-\Phi_b$. Since $\Tr[M_b\Phi_b]=0$ and $H_\gamma(I_4/4\Vert\Phi_b)=3/4$ for every $\gamma\geq1$, applying Proposition~\ref{prop:new-quantum-hs-correction} locally and averaging over the $n$ pairs gives the exact positive quantum bias
\[
b_w=\ell_{\rho,\lambda}(w)-\mathbf E_{S\sim P^n}\widehat\ell_{\rho,\lambda}(w,S)
 =\frac{3\lambda}{4}=:B=0.0375<c^\star. 
\]
The local decomposition is important: applying the quantum hockey-stick inequality only to the full tensor-product state can be looser. For this construction the local infimum is already attained at $\gamma=1$. Because the sign $b_w=B>0$ is also known from~\eqref{eq:example-loss-transform}, we can refine the two tails separately. For a fixed $w$, one-sided Hoeffding--Chernoff bounds give, for $\epsilon>B$,
\begin{equation}
 P^n(E_{\epsilon,w})\leq\theta_{\rm sH}(\epsilon)
 :=\min\left\{1, 
 e^{-\frac{2n(\epsilon-B)^2}{(1-\lambda)^2}}
 +e^{-\frac{2n(\epsilon+B)^2}{(1-\lambda)^2}}\right\}.
 \label{eq:revisit-signed-hoeffding-tail}
\end{equation}
This is a sign-aware specialization of the refined reference-tail argument in Theorem~\ref{thm:new-exact-quantum-reference-tail}. 

\subsection{Bell-Augmented QNN Selection}
\label{subsec:qnn-bell-revisit}

\begin{figure}[t]
 \centering
 \ifshortver
 \includegraphics[width=0.8\linewidth]{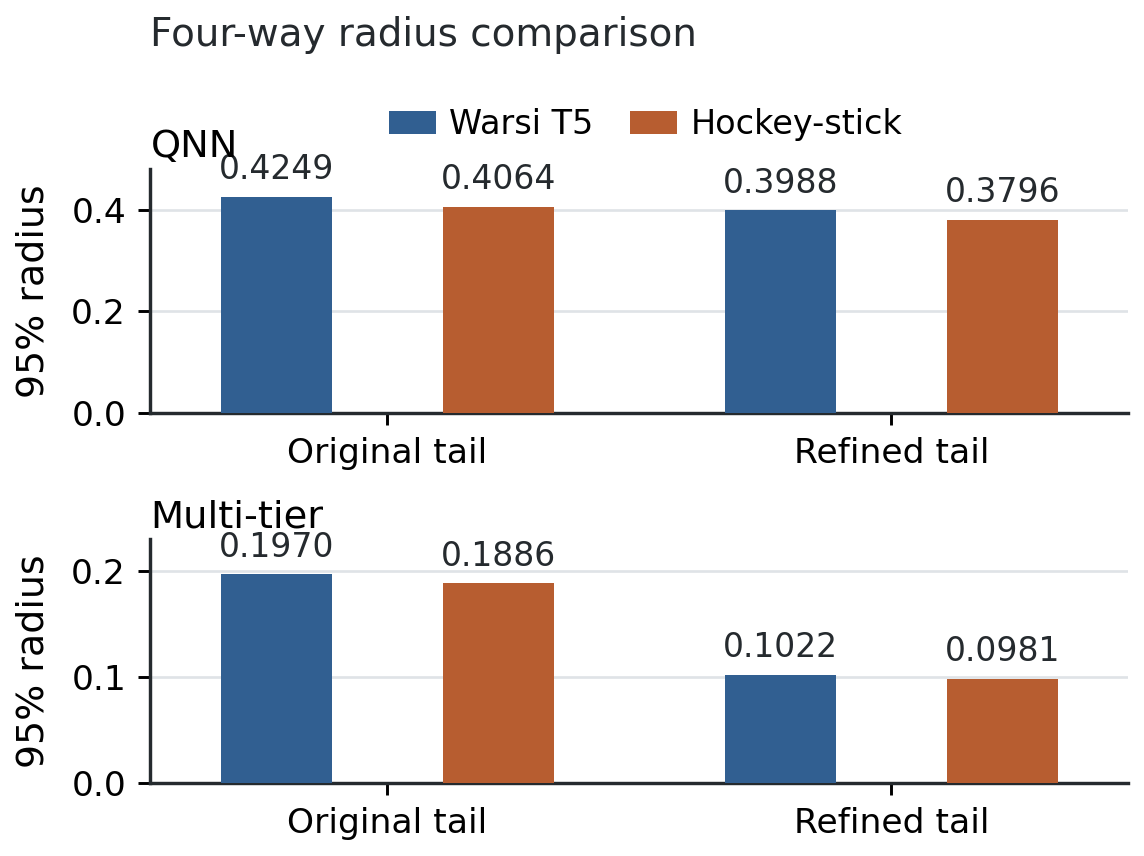}
 \else
 \includegraphics[width=0.5\linewidth]{Figure/fig_revised/four_way_bars.png}
 \fi
 \caption{Four-way comparison for the Bell-augmented QNN ($n=16$) and multi-tier channel ($n=100$, $m=0.093$), with $\lambda=\delta=0.05$. The outer refinement is classical hockey-stick divergence. The inner refinement uses the local quantum hockey-stick correction and sign-aware Hoeffding--Chernoff bounds for QNN, or the Bernoulli Chernoff rate for multi-tier.}
 \label{fig:revisit-four-way}
\end{figure}

For the QNN selection model of Section~\ref{subsec:qnn-bell-classical}, we keep the same Gibbs channel and $n=16$. Rather than evaluating a model-specific Chernoff rate for each circuit, we use the sign-aware Hoeffding bound in~\eqref{eq:revisit-signed-hoeffding-tail}. This bound combines the known quantum bias $B$ with the boundedness of the Brier loss under the i.i.d.\ reference sample, and therefore does not require the full per-circuit loss distribution. At confidence $95\%$, refining only the reference tail reduces the radius from $0.42486$ to $0.39876$, while combining the reference-tail and classical change-of-measure refinements further reduces it to $0.37962$; see Fig.~\ref{fig:revisit-four-way}.

\subsection{Multi-Tier Randomized-Reveal Channel}
\label{subsec:multitier-bell-revisit}

For the model of Section~\ref{subsec:multitier-bell-classical}, the complete fixed-$w$ loss distribution is available. Let $p_w=P(Z=w)$ and $N_w\sim\operatorname{Bin}(n,p_w)$ under the product reference law. By~\eqref{eq:example-loss-transform},
$\operatorname{gen}_\lambda(w,S)=B+(1-\lambda)(N_w/n-p_w)$.
Thus the Bernoulli Chernoff rate function gives the more informative reference tail
\begin{equation}
 \begin{split}
 \theta_w^{\rm Ber}(\epsilon) := \min\big\{1, &
 e^{-n d(p_w+\frac{\epsilon-B}{1-\lambda} \Vert p_w)} + e^{-n d(p_w-\frac{\epsilon+B}{1-\lambda} \Vert p_w)}\big\},
 \end{split}
 \label{eq:revisit-bernoulli-tail}
\end{equation}
for $\epsilon>B$, where $d(\cdot\Vert\cdot)$ denotes binary relative entropy. 
A Chernoff term is set to zero when its threshold lies outside $[0,1]$, since the corresponding binomial tail is then impossible.
We substitute $\Theta_{P_W}(\epsilon)=\sum_wP_W(w)\theta_w^{\rm Ber}(\epsilon)$ into the original smooth-max event transfer or the hockey-stick inequality~\eqref{eq:new-refined-classical-hs}.
At $m=0.093$ and $n=100$, refining only the reference tail reduces Warsi et al.'s radius from $0.19701$ to $0.10220$; combining both refinements gives $0.09810$.

\begin{figure}[t]
 \centering
 \ifshortver
 \includegraphics[width=.8\linewidth]{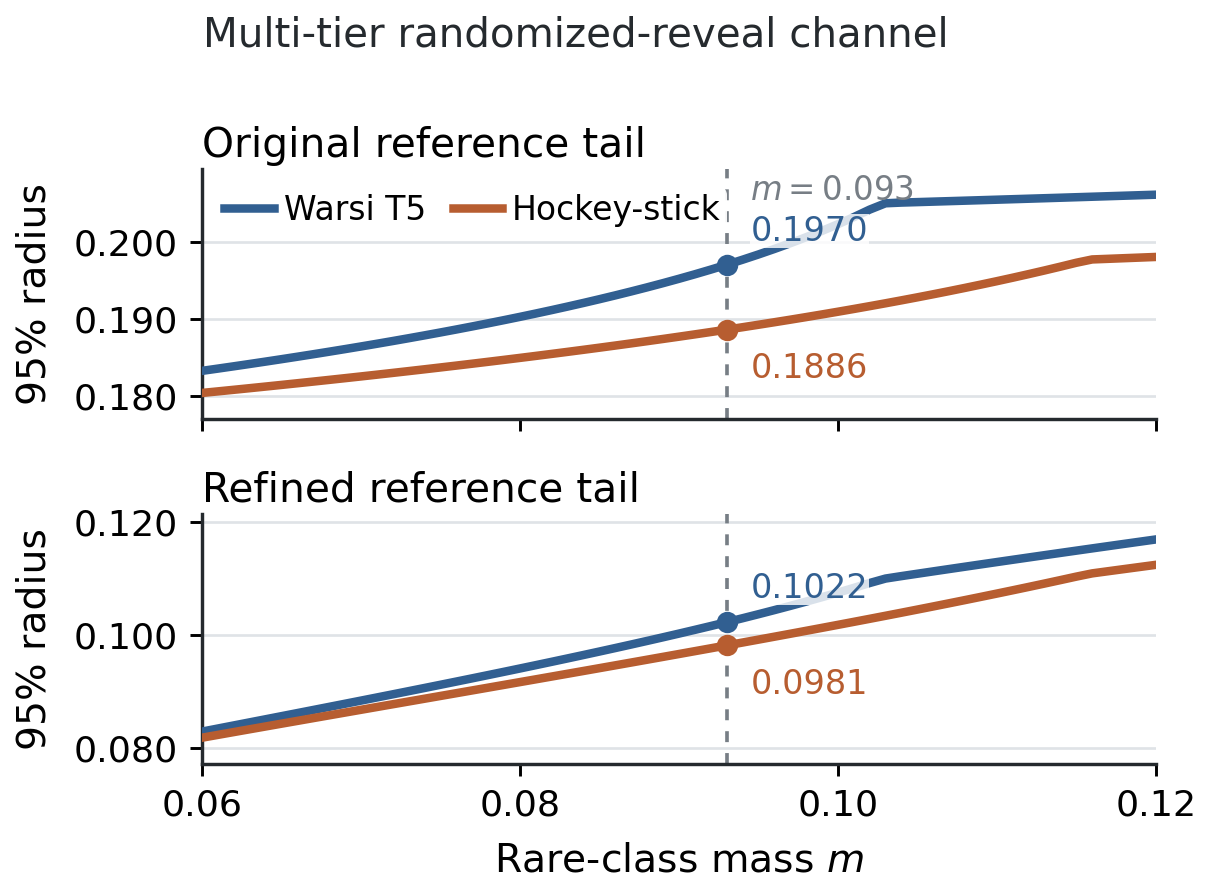}
 \else
 \includegraphics[width=.5\linewidth]{Figure/fig_revised/multitier_four_curves_cropped.png}
 \fi
 \caption{Four-way comparison for the multi-tier channel as the rare-subgroup mass $m$ varies. The original and refined outer inequalities are respectively Warsi's smooth-max bound and classical hockey-stick divergence. The refined inner bound combines the exact Bell-state bias with Bernoulli Chernoff concentration.}
 \label{fig:revisit-multitier-curves}
\end{figure}

\section{Concluding Remarks}
\label{sec:discussion}

We developed high-probability generalization bounds for classical-quantum learning by refining two components of the framework of \cite{warsi2026generalization}: the outer classical change-of-measure step and the inner quantum reference-tail bound. The former is improved using indicator-DPI and alternative information measures, while the latter is refined through loss-sensitive quantum hockey-stick inequalities and sharper concentration. The two refinements are modular and can be applied separately or jointly, as illustrated by our examples with nonzero quantum correction.

A different approach was recently taken by \cite{dasgupta2026privacy}, where the learning problem is analyzed through a single global classical-quantum divergence, without introducing a separate correction term such as $c^\star$. Understanding more precisely the relation between this global formulation and the two-layer decomposition considered here is an interesting direction for future work. In particular, it would be useful to develop a more unified quantum-DPI framework for the reference-tail step, and to investigate whether quantum analogues of other information measures, such as maximal leakage, can yield further improvements. Another direction is to study more systematically the connection between these high-probability generalization bounds and quantum differential privacy \cite{dasgupta2026privacy}.

\ifshortver
\newpage
\fi

\bibliographystyle{IEEEtran}
\bibliography{ref.bib}

\newpage

\clearpage

\appendices

\section{Proof of Theorem \ref{thm:exact-f-outer}}
\label{app::exact-f-outer}
\begin{proof}
Let $p=P_{WS}(E_\epsilon)$ and $q_R=Q_R(E_\epsilon)$.
By data processing through the indicator of $E_\epsilon$,
\[
J_f(R_W)\geq d_f(p\Vert q_R).
\]
If $p\leq\theta_\epsilon$, then
$p\leq\mathfrak R_f(\theta_\epsilon,J_f(R_W))$ trivially.
Otherwise, $q_R\leq\theta_\epsilon<p$, and monotonicity of the binary
$f$-divergence in its second argument gives
\[
d_f(p\Vert\theta_\epsilon)
\leq
d_f(p\Vert q_R)
\leq
J_f(R_W),
\]
which proves~\eqref{eq:exact-f-event-bound}.

For the high-probability statement, choose $\epsilon$ such that
$\theta_\epsilon=q_f^\star(\delta,J_f(R_W))$.
If $P_{WS}(E_\epsilon)>\delta$, then monotonicity of
$d_f(u\Vert v)$ for $u\geq v$ would imply
\[
d_f\bigl(P_{WS}(E_\epsilon)\Vert q_R\bigr)
>
d_f\bigl(\delta\Vert
q_f^\star(\delta,J_f(R_W))\bigr)
=
J_f(R_W),
\]
contradicting the data processing inequality.
Thus $P_{WS}(E_\epsilon)\leq\delta$, and substituting the expression
for $\theta_\epsilon$ gives the high probability bound at the end.
\end{proof}

\section{Special $f$-Divergence Bounds}
\label{app:special-f}

Fix  $\delta\in(0,1)$ and an admissible reference law
 $R_W P^n$ such that
 $P_{WS}\ll R_W P^n$.
The KL, Pearson  $\chi^2$, and squared Hellinger bounds below
follow from Theorem~\ref{thm:exact-f-outer}.
The hockey-stick bound is obtained separately from its direct
event inequality.
For each specialization, we find  $q^\star\in(0,\delta]$
such that  $P_{WS}(E_\epsilon)\leq\delta$
if  $R_W P^n(E_\epsilon)\leq q^\star$. Therefore exist $\epsilon$ such that  $\theta_\epsilon\leq q^\star$. Setting
\[
\epsilon=r(q^\star)
:=
c^\star+
\sqrt{\frac{2\tau^2}{n}\log\frac{2}{q^\star}}
\]
gives  $\theta_{r(q^\star)}=q^\star$, and hence
\begin{equation}
\Pr \left\{
|\operatorname{gen}(W,S)|\leq r(q^\star)
\right\}
\geq 1-\delta.
\label{eq:special-f-highprob}
\end{equation}
For the first three cases,  $q^\star$ is the unique solution
in  $(0,\delta]$ of
\[
d_f(\delta\Vert q^\star)=J_f(R_W),
\qquad
J_f(R_W):=D_f(P_{WS}\Vert R_W P^n),
\]
provided that such a positive solution exists.

\begin{itemize}

\item \textbf{KL divergence.}
Take
\[
f(t)=t\log t.
\]
Then
\[
D_f(P\Vert Q)=D(P\Vert Q)
\]
is the Kullback--Leibler (KL) divergence, 
and
\[
d_{\rm KL}(u\Vert v)
=
u\log\frac{u}{v}
+(1-u)\log\frac{1-u}{1-v}.
\]
Define
\[
J_{\rm KL}(R_W)
:=
D \left(P_{WS} \middle\Vert  R_WP^n\right).
\]
Since
\[
\lim_{q\downarrow0}
d_{\rm KL}(\delta\Vert q)
=+\infty,
\]
the positive confidence root exists for every finite
$J_{\rm KL}(R_W)$ and is the unique solution of
\begin{equation}
\delta\log\frac{\delta}{q}
+(1-\delta)\log\frac{1-\delta}{1-q}
=
J_{\rm KL}(R_W).
\label{eq:qstar-kl}
\end{equation}
We denote the unique solution by
$q_{\rm KL}^\star(\delta,J_{\rm KL}(R_W))$.
For the product reference $R_W=P_W$,
\[
J_{\rm KL}(P_W)=I(S;W).
\]

\item \textbf{Pearson $\chi^2$ divergence.}
Take
\[
f(t)=(t-1)^2.
\]
Then
\[
D_f(P\Vert Q)=\chi^2(P\Vert Q)
\]
is the Pearson $\chi^2$ divergence, and
\begin{equation}
d_{\chi^2}(u\Vert v)
=
\frac{(u-v)^2}{v(1-v)}.
\label{eq:binary-chi2}
\end{equation}
Let
\[
J_{\chi^2}(R_W)
:=
\chi^2 \left(
P_{WS} \middle\Vert  R_WP^n
\right).
\]
The positive confidence root always exists for finite
$J_{\chi^2}(R_W)$ and we denote it by
\begin{equation}
q_{\chi^2}^\star(\delta,J)
=
\frac{
J+2\delta-
\sqrt{J^2+4J\delta(1-\delta)}
}{
2(1+J)
}.
\label{eq:qstar-chi2}
\end{equation}
Here  $J=J_{\chi^2}(R_W)$.

\item \textbf{Squared Hellinger distance.}
Use the convention
\[
H^2(P,Q)
:=
\int
\left(
\sqrt{\frac{dP}{d\mu}}
-
\sqrt{\frac{dQ}{d\mu}}
\right)^2d\mu,
\]
where $\mu$ is some auxiliary measure such that $P, Q \ll \mu$, which corresponds to
\[
f(t)=(\sqrt t-1)^2.
\]
Its binary restriction is
\begin{equation}
d_{H^2}(u\Vert v)
=
2-2\left[
\sqrt{uv}
+
\sqrt{(1-u)(1-v)}
\right].
\label{eq:binary-hellinger}
\end{equation}
Let
\[
J_{H^2}(R_W)
:=
H^2 \left(
P_{WS},
R_WP^n
\right).
\]
Unlike KL and Pearson $\chi^2$, squared Hellinger distance is
bounded. Define
\[
L_{H^2}(\delta)
:=
\lim_{q\downarrow0}
d_{H^2}(\delta\Vert q).
\]
Using~\eqref{eq:binary-hellinger}, we obtain
\[
L_{H^2}(\delta)
=
2\left(1-\sqrt{1-\delta}\right).
\]
Hence, a positive confidence root exists precisely when
\begin{equation}
J_{H^2}(R_W)
<
L_{H^2}(\delta)
=
2\left(1-\sqrt{1-\delta}\right).
\label{eq:hellinger-nonvacuous}
\end{equation}
Under this condition, define
\[
a_\delta:=\arcsin\sqrt{\delta},
\qquad
\phi_H
:=
\arccos\left(
1-\frac{J_{H^2}(R_W)}{2}
\right).
\]
Then the lower-branch root is
\begin{equation}
q_{H^2}^\star
=
\sin^2(a_\delta-\phi_H),
\label{eq:qstar-hellinger}
\end{equation}
If \eqref{eq:hellinger-nonvacuous} fails, the event inequality from
Theorem~\ref{thm:exact-f-outer} remains valid, but this Hellinger
information value alone does not yield a positive lower reference
probability and hence does not give a finite radius through the above
inversion.
\item \textbf{hockey-stick divergence}
We next treat classical hockey-stick divergence separately, Although hockey-stick divergence is an $f$-divergence with $f_\gamma(t)=(t-\gamma)_+$, its generator is not strictly convex. We therefore use its defining event inequality directly and later use examples to show its advantages.

For $\gamma\geq 1$, let $E_\gamma(P\Vert Q):=\sup_{E}\{P(E)-\gamma Q(E)\}$. 
Define $\Delta_\gamma(R_W) :=E_\gamma\big(P_{WS}\Vert P^nR_W\big)$. 
Its defining event inequality gives, for every $\epsilon>0$,
\begin{equation}
 P_{WS}(E_\epsilon)
 \leq \gamma Q_R(E_\epsilon)+\Delta_\gamma(R_W)
 \leq \gamma\theta_\epsilon+\Delta_\gamma(R_W).
 \label{eq:classical-hockey-event-main}
\end{equation}
Consequently, if $\Delta_\gamma(R_W)<\delta$, then
\begin{equation}
 \Pr \left\{
 |\operatorname{gen}(W,S)|\leq
 c^\star+
 \sqrt{\frac{2\tau^2}{n}
 \log \left(\frac{2\gamma}
 {\delta-\Delta_\gamma(R_W)}\right)}
 \right\}\geq 1-\delta.
 \label{eq:classical-hockey-radius}
\end{equation}
The radius may be minimized jointly over $\gamma\geq 1$ and $R_W$. 

\end{itemize}

\section{Sibson--R\'enyi Information and Maximal Leakage}
\label{app:Maximal-Leakage}
For finite $\beta>1$, $w\in\supp(P_W)$, the infimum in
$I_\beta^{\mathrm{Sib}}(S;W)$ is attained by
\[
R_W^\star(w)
=
\frac{
\left(\mathbf E_{S\sim P^n}
P_{W\mid S}(w\mid S)^\beta\right)^{1/\beta}
}{
\sum_{v\in\supp(P_W)}
\left(\mathbf E_{S\sim P^n}
P_{W\mid S}(v\mid S)^\beta\right)^{1/\beta}
}.
\]
Set $p=P_{WS}(E_\epsilon)$ and
$q=Q_{R_W^\star}(E_\epsilon)$.
By~\eqref{eq:aux-reference-tail}, $q\leq\theta_\epsilon$.
Applying data processing to the indicator of $E_\epsilon$ gives
\[
d_\beta(p\Vert q)
\leq
D_\beta(P_{WS}\Vert Q_{R_W^\star})
=
I_\beta^{\mathrm{Sib}}(S;W).
\]
If $p\leq\theta_\epsilon$, then
\eqref{eq:sibson-event-bound} is immediate. Otherwise,
$p>\theta_\epsilon\geq q$, so binary monotonicity gives
 $
d_\beta(p\Vert\theta_\epsilon)
\leq d_\beta(p\Vert q)
\leq I_\beta^{\mathrm{Sib}}(S;W).
$
This proves~\eqref{eq:sibson-event-bound}.

For $\delta\in(0,1)$, take $\epsilon$ equal to the radius
inside~\eqref{eq:sibson-highprob}. Then
 $
\theta_\epsilon
=
q_\beta^\star\bigl(
\delta,I_\beta^{\mathrm{Sib}}(S;W)
\bigr).
$
By the definition of $q_\beta^\star$ and binary
monotonicity,
 $
\mathfrak R_\beta\bigl(
\theta_\epsilon,I_\beta^{\mathrm{Sib}}(S;W)
\bigr)=\delta.
$
Thus~\eqref{eq:sibson-event-bound} proves
\eqref{eq:sibson-highprob}.

For finite $\mathcal W$, optimization over $R_W$ yields
\[
I_\beta^{\mathrm{Sib}}(S;W)
=
\frac{\beta}{\beta-1}
\log\sum_{w\in\mathcal W}
\left(\mathbf E_{S\sim P^n}
P_{W\mid S}(w\mid S)^\beta\right)^{1/\beta}.
\]
Each term inside the sum converges to
$\operatorname*{ess sup}_{s\sim P^n}
P_{W\mid S}(w\mid s)$ as $\beta\to\infty$.
Hence
$I_\beta^{\mathrm{Sib}}(S;W)\to\mathcal L(S\to W)$.
Moreover, for $q\in(0,\delta]$,
$d_\beta(\delta\Vert q)\to\log(\delta/q)$.
The finite-order probability threshold therefore converges to
\[
q_\beta^\star\bigl(
\delta,I_\beta^{\mathrm{Sib}}(S;W)
\bigr)
\longrightarrow
\delta e^{-\mathcal L(S\to W)}.
\]

To establish the endpoint event bound directly, write
 $
M_w:=
\operatorname*{ess sup}_{s\sim P^n}
P_{W\mid S}(w\mid s).
$
The uniform fiberwise estimate gives
\[
\begin{aligned}
P_{WS}(E_\epsilon)
&=
\sum_{w\in\mathcal W}
\int_{E_{\epsilon,w}}
P_{W\mid S}(w\mid s) P^n(\mathrm ds)\\
&\leq
\theta_\epsilon\sum_{w\in\mathcal W}M_w
=
e^{\mathcal L(S\to W)}\theta_\epsilon.
\end{aligned}
\]
Taking the minimum with $1$ proves $P_{WS}(E_\epsilon) \leq \min\{1,e^{\mathcal L(S\to W)}\theta_\epsilon\}$. At the radius inside~\eqref{eq:maximal-leakage-highprob}, $\theta_\epsilon=\delta e^{-\mathcal L(S\to W)}$; substitution proves~\eqref{eq:maximal-leakage-highprob}.

For $P_W$-almost every $w$, let
\[
M(w):=
\operatorname*{ess sup}_{s\sim P^n}
\frac{\mathrm dP_{S\mid W=w}}{\mathrm dP^n}(s).
\]
Then
\[
\begin{aligned}
P_{WS}(E_\epsilon)
&=
\mathbf E_{W\sim P_W}
P_{S\mid W}(E_{\epsilon,W})\\
&\leq
\mathbf E_{W\sim P_W}
\left[M(W)P^n(E_{\epsilon,W})\right]\\
&\leq
\theta_\epsilon\mathbf E_{W\sim P_W}M(W)
=
e^{\mathcal L(S\to W)}\theta_\epsilon.
\end{aligned}
\]
The event and high-probability bounds follow as in the
finite-output case.

\section{Proof of Lemma \ref{lem:new-loss-quantum-hs}}
\label{app::new-loss-quantum-hs}
\begin{proof}
Since $\Tr(\omega-\sigma)=0$, $\Tr[L(\omega-\sigma)]=d\Tr[M(\omega-\sigma)]$. 
For every $\gamma\geq 1$,
\begin{align*}
  &  \Tr[M(\omega-\sigma)] \\
& =
\Tr[M(\omega-\gamma\sigma)]
+(\gamma-1)\Tr[M\sigma] \\
& \leq
\mathsf H_\gamma(\omega\Vert\sigma)
+(\gamma-1)\Tr[M\sigma]
\end{align*}
Optimizing over $\gamma$ proves the first inequality; the second
follows by interchanging $\omega$ and $\sigma$.
\end{proof}

\section{Proof of Theorem \ref{thm:new-exact-quantum-reference-tail}}
\label{app::new-exact-quantum-reference-tail}

\begin{proof}
By~\eqref{eq:new-quantum-bias-interval},
\[
\{\operatorname{gen}(w,S)>\epsilon\}
\subseteq
\left\{
m_w-\frac1n\sum_{i=1}^nX_w(Z_i)
>
\epsilon-B_{\mathrm{QHS}}^+(w)
\right\},
\]
and
\[
\{\operatorname{gen}(w,S)<-\epsilon\}
\subseteq
\left\{
\frac1n\sum_{i=1}^nX_w(Z_i)-m_w
>
\epsilon-B_{\mathrm{QHS}}^-(w)
\right\}.
\]
Applying the corresponding one-sided Chernoff bounds and summing gives $P^n(E_{\epsilon,w}) \leq \theta_w^{\mathrm{ref}}(\epsilon).$. 
Under the product reference law $P^nR_W$, the bad-event probability is therefore at most $\Theta_R(\epsilon)$. Applying the classical hockey-stick event inequality yields~\eqref{eq:new-refined-classical-hs}; the general $f$-divergence statement follows from the same indicator-DPI argument.
\end{proof}

\end{document}